\documentclass{ws-jai}
\usepackage[flushleft]{threeparttable}
\usepackage{natbib}
\usepackage{soul}

\usepackage[colorlinks=true,linkcolor=blue,citecolor=blue,urlcolor=blue]{hyperref}
\usepackage{circuitikz}
\usepackage{subcaption}

\begin{document}

\catchline{}{}{}{}{} 

\markboth{J. Zhou et al.}{High-Z: A Three-octave spectrometer}

\title{High-Z: A Three-Octave Spectrometer for Global 21-cm Measurements at Meter Wavelengths}

\author{Joy Zhou$^{1}$$^{2}$, Abdulla Alhosani$^{2}$$^{3}$, Dylan Reilly$^{2}$, Olga Navros$^{2}$, Gwyneth Luster$^{2}$, Anh Ramirez$^{2}$, Theo Dardia$^{2}$, Norris Bach$^{2}$, José Miguel Jáuregui-García$^{4}$, Jeffrey B. Peterson$^{2}$ }

\address{
$^{1}$joyphysics@cmu.edu \\
$^{2}$Department of Physics, Carnegie Mellon University, Pittsburgh, PA 15217, USA\\
$^{3}$Physics Department, College of Science, United Arab Emirates University, PO Box 15551, Al-Ain, UAE\\
$^{4}$Canadian Institute for Theoretical Astrophysics, University of Toronto, ON M5S 3H8, Canada\\
}

\maketitle

\corres{$^{1}$Corresponding author.}

\begin{history}
\received{(to be inserted by publisher)};
\revised{(to be inserted by publisher)};
\accepted{(to be inserted by publisher)};
\end{history}

\begin{abstract}
High-Z uses an electrically-short antenna with a very wide, achromatic beam pattern to provide three-octave spectra of the sky. The goal of the experiment is to study the formation of the first-stars via 21--cm absorption of Cosmic Background Radiation at redshifts from 6 to 55. Novel instrumentation presented includes: scaled, radial-extended, disc-cone antenna set, high-impedance low-noise amplifier, and calibration sources that employ a single-mode blackbody, noise diodes and delay-lines. 

\end{abstract}


\section{Introduction}
The redshifted 21-cm hyperfine transition of Hydrogen can be used to study the thermal and ionization state of gas during the period between the formation of the first stars and the completion of reionization \citep{Prit&Loeb_21cmcosmology_2012}. This period spans from $\sim 100$ million to 1 billion years after the Big Bang. At the start of this period the Baryonic component of the universe, consisting of neutral hydrogen and helium gases, had not yet coalesced sufficiently to form stars. By the end, stars have formed, and some high-mass stars have evolved to produce compact remnants including white dwarfs, neutron stars, and black holes, all of which are concentrated in proto-galaxies.  During this period the broadly distributed hydrogen gas is first excited by stellar UV emission, then heated by X-rays and ultimately ionized. High-Z specifically targets cosmic dawn era, when the first stars began producing ultraviolet emission. This radiation interacted with the surrounding mostly-neutral hydrogen gas, affecting both its kinetic and hyperfine spin temperatures \citep{Furlanetto_cosmoatlowfreq_2006, Madau_21cmTomography_1997, Prit&Loeb_21cmcosmology_2012, Fialkov_CompleteHist_2013,Cohen_ChartingParameter_2017}, resulting in a predicted spectral distortion of the sky-averaged Cosmic Background brightness temperature in the form of a broad absorption feature. The era of formation of the first stars is called ``cosmic dawn'', and the spectral distortion of the CMB in the 10 to 250 MHz frequency range is called ``the global 21-cm signal'', where global implies its presence in an all-sky average.

\begin{figure}[h]
    \centering
    \includegraphics[width=0.9\linewidth]{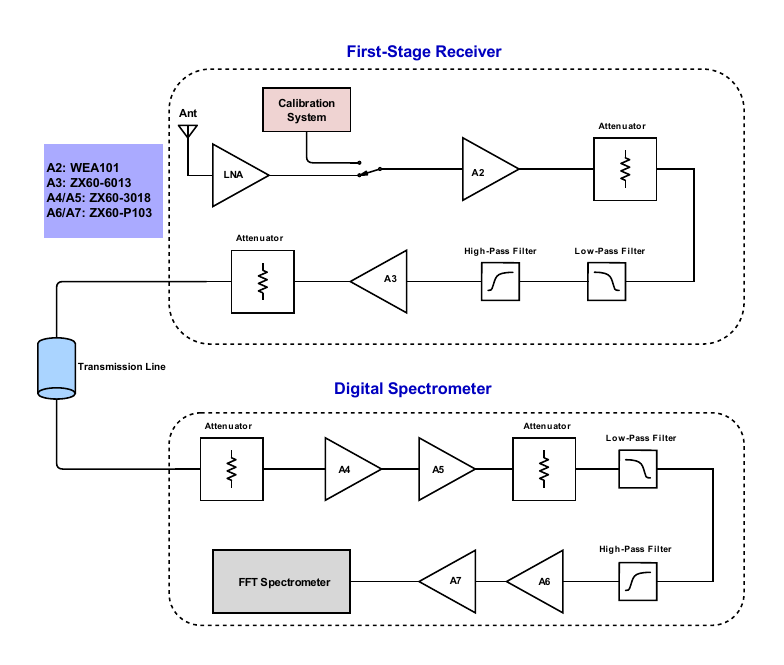}
    \caption{{\bf The block diagram of the High-Z experiment.} The First-Stage Receiver contains the Low Noise Amplifier (LNA) and the calibration system. The Receiver connects via a 61-m coaxial transmission line to the Digital Spectrometer which reads out the signal using an FFT spectrometer.}
    \label{fig:system-block-diagram}
\end{figure}

Here we describe a new instrument, High-Z, designed to search for the predicted absorption feature. The block diagram of the instrument is shown in Figure \ref{fig:system-block-diagram} and photos of one of the antennas are shown in Figure \ref{fig:ant4}. The design uses a set of four scaled, radial-extended, disc-cone antennas. A low-noise amplifier reads the antenna voltage with an impedance higher than the antenna impedance. This intentional mismatch allows for a very smooth multi-octave antenna response. The system is calibrated using a novel single-mode blackbody, noise diodes and delay-lines, all of which are described below. The instrument has been deployed and tested at multiple sites two of which are described below. 

A key challenge in the effort to detect the global 21-cm signal is the presence of Galactic foreground emission, which is four orders of magnitude brighter than the predicted signal at 100 MHz \citep{rogers_spectral_2008,mozdzen_spectral_2019,mckay_precise_2026}.  In this frequency range, Galactic emission typically has a brightness temperature spectrum $T_{gal} \propto \nu^{-2.5}$. The Galactic foreground is removed by fitting smooth functions, such as power laws, or low order polynomials, to the measured brightness temperature of the sky, leaving an all-sky residual which includes the target absorption feature.  In discussing the engineering trade-offs involved in the instrument design, we keep in mind the bright foreground with its smooth, steeply-declining spectrum. High dynamic range and precise calibration are therefore goals of the design process.

\section{Antenna Design}

The absorption feature we are looking for is predicted to have a depth of about 200 mK and a width ranging from one-half to one octave, with a minimum in the frequency range of 30 to 200 MHz \citep{Prit&Loeb_21cmcosmology_2012}. Astronomical line detections are more convincing when they are accompanied by a baseline of null results outside the region of interest. The null region should have a width several times that of the absorption feature. The High-Z frequency range therefore covers three octaves.

To achieve this wide bandwidth, we designed a lightly-loaded, electrically-short vertical antenna based on the active monopole concept. Calibrated antennas of this type for Electro-Magnetic Compliance testing are commercially available with NIST traceable calibration \citep{camell_nist_1991}. One commercially available antenna we tested consisted of a 1 meter long, 6 mm diameter vertical rod over a horizontal ground plane, with the antenna voltage measured using a high impedance amplifier based on a 1970's era 2N4416 JFET. This unit provides a frequency-independent response from 30 Hz to 50 MHz, a 20 octave range. 

The Ultra-Wide-Band response of such antennas is available because the antenna responds to DC electric fields. The High-Z project extends this concept to higher frequencies and employs a quieter high impedance Low Noise Amplifier (LNA).  
\begin{figure}[h]
    \centering
    \begin{subfigure}[b]{0.48\textwidth}
        \centering
        \includegraphics[angle=270, width=\textwidth]{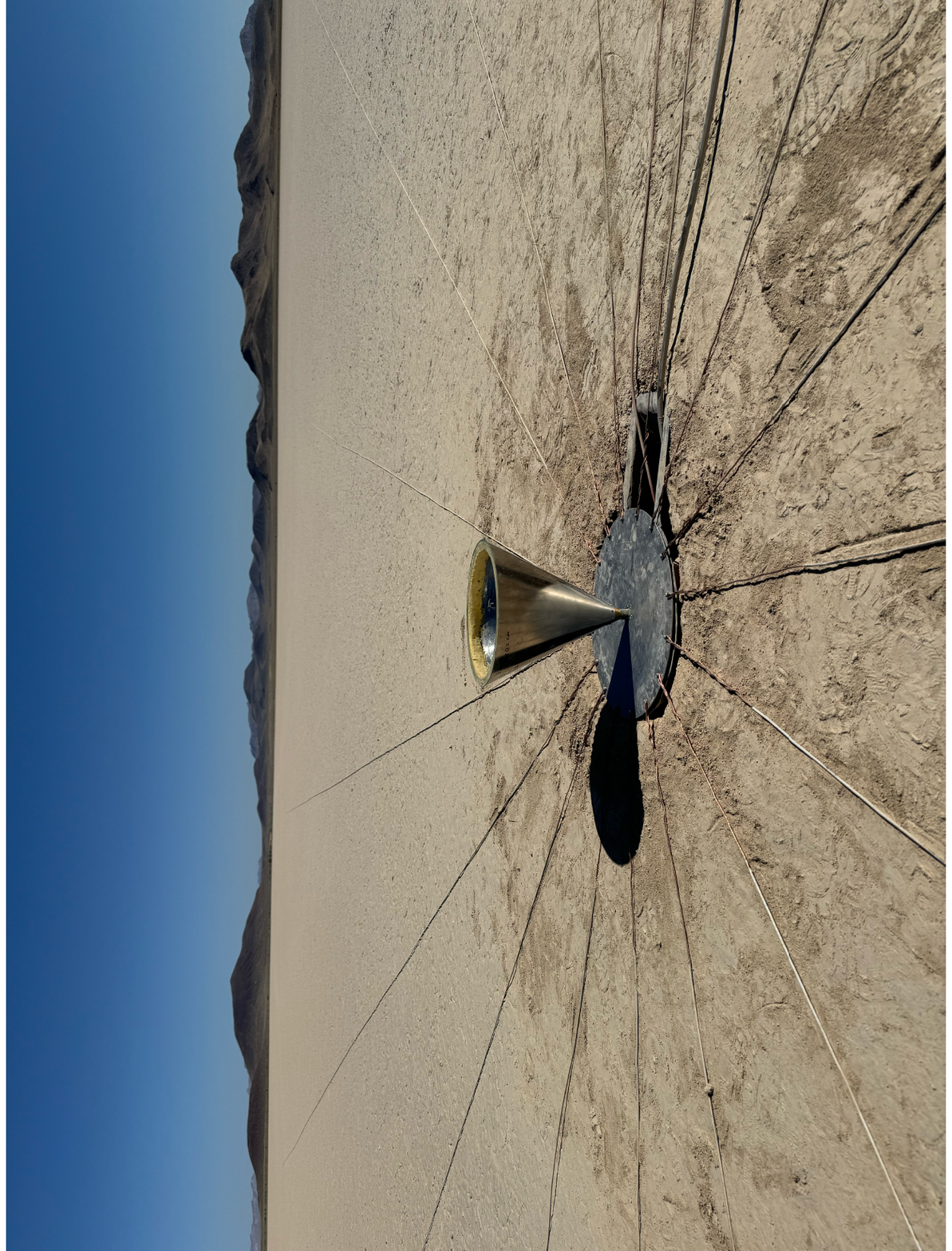}
        \caption{Antenna 4 at Lunar Dry Lake.}
        \label{fig:ant4_left}
    \end{subfigure}
    \hfill 
    \begin{subfigure}[b]{0.48\textwidth}
        \centering
        \includegraphics[width=\textwidth]{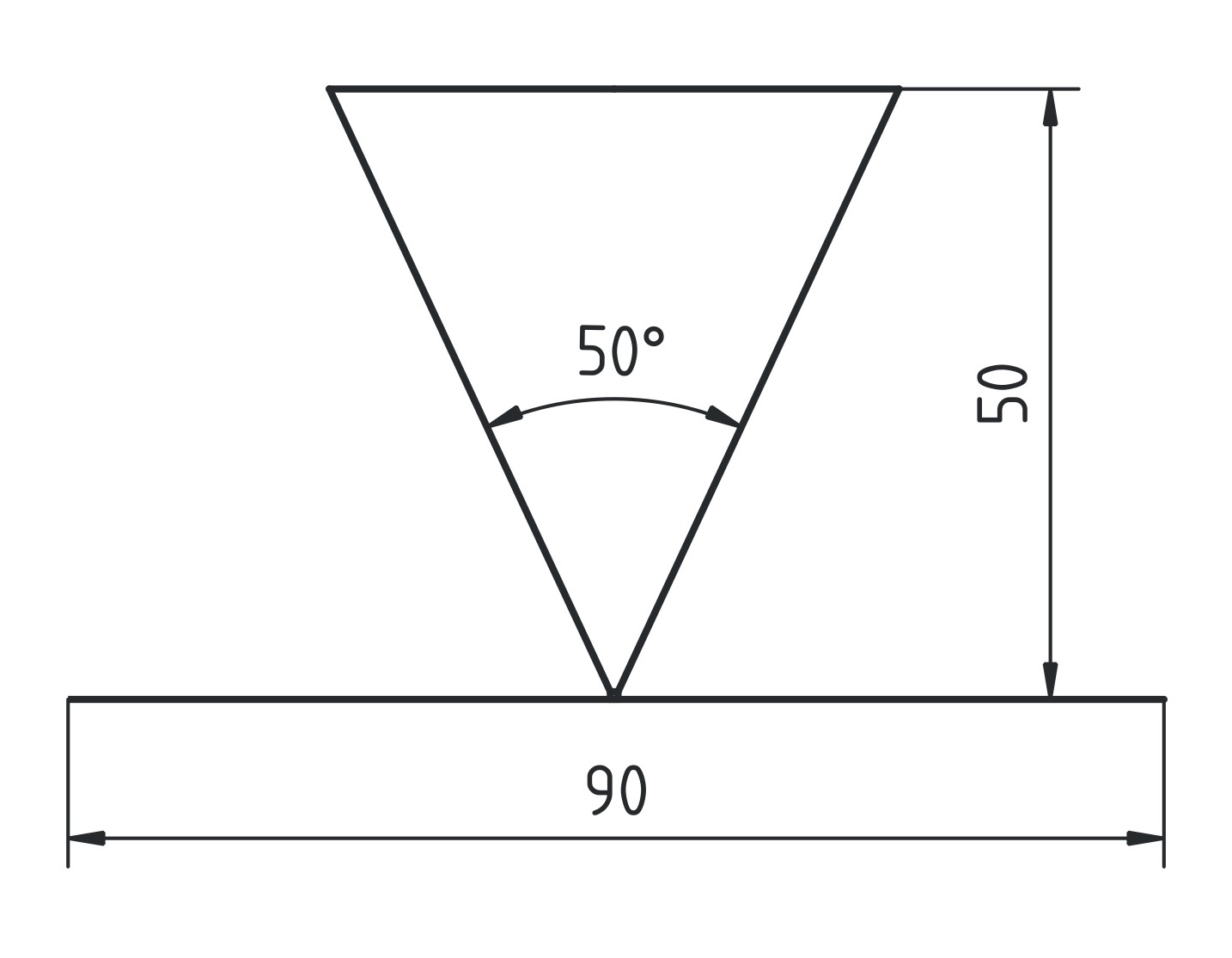} 
        \caption{Cross-sectional view.}
        \label{fig:ant4_right}
    \end{subfigure}

    \caption{{\bf Antenna configurations.} (a) Antenna 4 at Lunar Dry Lake. The First-Stage Receiver is below-grade. (b) Cross-sectional view of antenna 4  (dimensions in cm).}
    \label{fig:ant4}
\end{figure}

Active monopole antennas have not been commonly used for radio astronomy because they have low power transfer efficiency at long wavelengths, which can reduce sensitivity by increasing the first-stage amplifier noise contribution. However, in our application, with the 75 MHz sky brightness around $5000 \, K$ and an amplifier noise temperature below $50 \, K$, we can accept a power transfer efficiency below 1 $\%$ without increasing integration time, making the active monopole configuration an effective choice. 

This type of antenna responds primarily to the electric field of the incident waves and is characterized using the Effective Height $h(\theta,\phi,\nu ) = V/E_{inc}$, the ratio of the voltage at the antenna terminal $V$ to the 
incident electric field $E_{inc}$. Here $\theta,\phi$ are the polar and azimuthal angles of the arriving wave and $\nu$ is the frequency. The axial symmetry of our conical antenna makes $h(\theta,\phi, \nu)$ independent of azimuth $\phi$. In the low frequency limit $h$ becomes independent of frequency, approaching the DC value, which can be determined by solving the electro-static boundary value problem for the antenna conductor geometry.

We use a set of four disc-cone antennas with identical geometry, scaled in size by a factor $(4/3)^N$. The use of scaled antennas provides an important systematic check: an astrophysical spectral feature should occur at the same frequency for all four antennas, whereas a feature associated with the antenna response is expected to shift in frequency, in inverse proportion to antenna size. Comparing sky-brightness measurements across the four antennas therefore helps distinguish sky signals from antenna-induced spectral structure. 

Figure \ref{fig:ant4} shows the Antenna 4 at the Nevada site. The cone angle is 50$^\circ$ and the disc-diameter/Cone-height ratio is 1.82. Attached to the perimeter of the disc are 16 insulated seven-strand copper radial wires of length 40 m and diameter 1.5 mm, placed on the soil surface.

The antennas are protected from wind and precipitation by radomes consisting of a cylindrical wall topped by a hemisphere. The radomes are made of a fiberglass--epoxy composite, similar to FR4 circuit-board material, approximately $0.5,\mathrm{mm}$ thick. Samples of the radome material, measured at normal incidence show a power reflection coefficient below $-40 \, \mathrm{dB}$ across the observing band, so we treat the radomes as electromagnetically transparent.

\section{Antenna Response}

We analyze the antenna response in three steps:  first we describe the unloaded response to uniform blackbody radiation, then consider loading, then characterize the effects of coupling to the soil.

\subsection{Blackbody Response}
When exposed to uniform blackbody radiation at absolute temperature $T$, the open circuit voltage variance at the antenna terminal has spectral density,
\begin{equation}
    \Delta V_{\mathrm{oc}}^2  = \dfrac{4\pi k_bT}{\epsilon_0 c^3} \cdot \left\langle h^2 \right\rangle \cdot \nu^2 \ d\nu 
    \label{sky_reponse_eqn}
\end{equation}
where $\epsilon_\circ$ is the permittivity of free space, c is the speed of light, $\left\langle h^2 \right\rangle$ is the all-sky average of $h^2(\theta,\phi,\nu)$, $k_b$
is the Boltzmann constant and we have adopted the Rayleigh-Jeans form of the Planck blackbody energy density.
For nonuniform sources, such as Galactic emission $\left\langle h^2 \right\rangle T$ is replaced by $\left\langle h^2T \right\rangle$ where the average is taken over elements of solid angle on the sky. The effective height function describes both the frequency-dependent amplitude of the antenna response and the angular weighting of the sky.

\subsection{Simulated Antenna Response}

\begin{figure}[htbp]
    \centering
    \includegraphics[width=\textwidth]{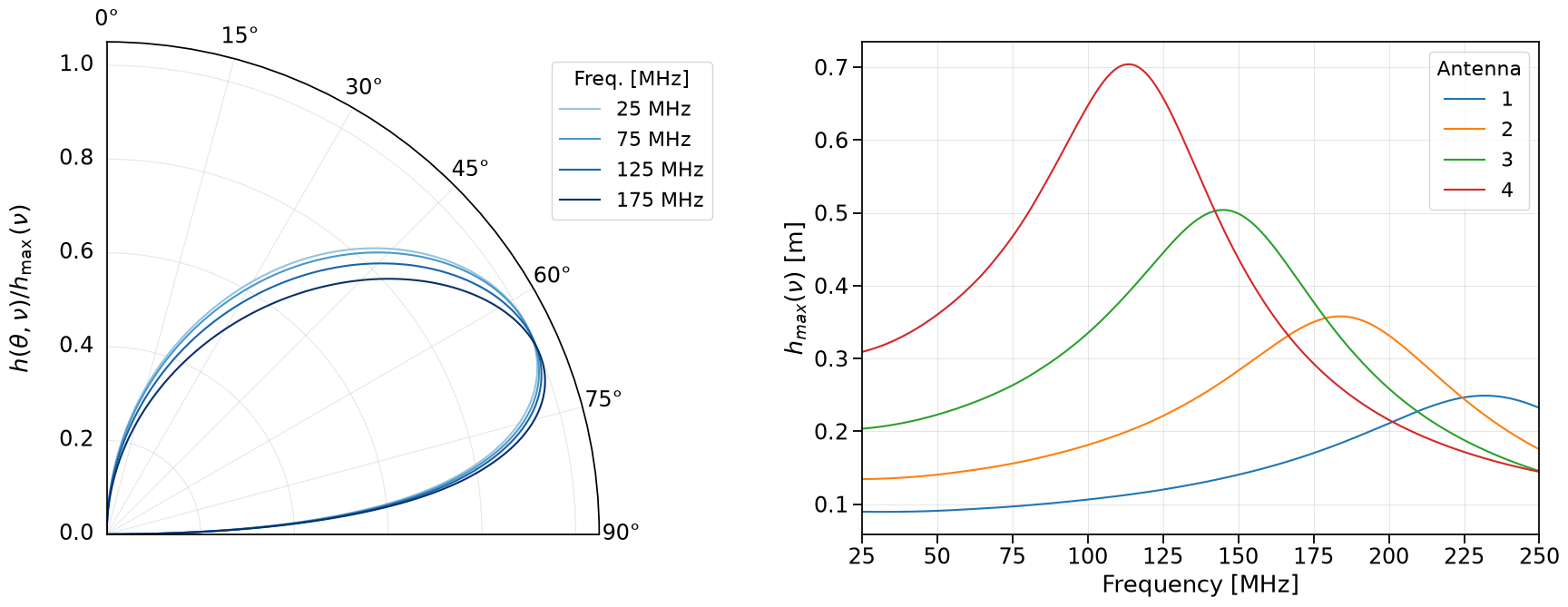}
    \caption{{\bf Calculated antenna response.}
    Left: Normalized effective-height patterns,
    $h(\theta,\nu)/h_{\max}(\nu)$, for Antenna 4 at selected frequencies.
    The beam shape remains nearly achromatic across the observing band.
    Right: Maximum effective height, $h_{\max}(\nu)$, for the four
    scaled antennas. The antenna response exhibits a broad resonance that
    shifts to lower frequency with increasing antenna size. 10 pF capacitive loading was used in this simulations.}
    \label{fig:combined_antenna}
\end{figure}

We model the antenna response using the FEKO computational electromagnetics software, version 2025.1.1 \citep{altair_feko_2025}, and present calculated effective height functions in Figure \ref{fig:combined_antenna}. 
We divide the response into two factors, the maximum effective height $h_{\max}(\nu)$ and the normalized angular response $h(\theta,\phi,\nu)/h_{\max}(\nu)$. The former describes the frequency dependence of the response, while the latter isolates changes in the beam shape. These simulation are done in receive-mode, in which a plane wave source illuminates the antenna, and voltages are measured at the antenna terminal.

The normalized beam patterns are nearly achromatic, as shown
for Antenna 4, in the left panel of Figure~\ref{fig:combined_antenna}, The polar patterns show a smooth, broad conical shape that varies only slightly with frequency. The main variation is a gradual shift in the elevation angle of maximum response by about $3^\circ$ across the observing band. The smaller antennas have even less variation of peak-response elevation angle.

This achromatic response is important for a global 21-cm measurement because the Galactic foreground is both bright and spatially structured. A frequency-dependent beam shape weights different regions of the sky differently with frequency, coupling Galactic angular structure into the sky-averaged spectrum. This coupling is called ``mode mixing'' in the 21-cm literature. Our nearly achromatic beam minimizes this spurious all-sky spectral structure and simplifies foreground removal.

The maximum effective height $h_{\max}(\nu)$, in the right panel of Figure \ref{fig:combined_antenna}, shows a broad resonance, with a peak frequency near the narrower quarter-wave resonance familiar in impedance-matched vertical antennas. For the smallest antenna, the resonance peak lies beyond the frequency range of the experiment, and the response approaches the desired flat response. However, even for our smallest antenna, the wings of the resonance cause a gradually rising response across our frequency range. 

A perfectly flat $h_{\max}(\nu)$ would be desirable, but is not required for the global 21-cm measurement. The frequency dependence of $h_{\max}$ is broad and smooth and can be characterized as part of the instrument response. 

\subsection{Capacitive Loading}
\label{sec}

\begin{figure}[htbp]
\centering
\includegraphics[width=0.75\textwidth]{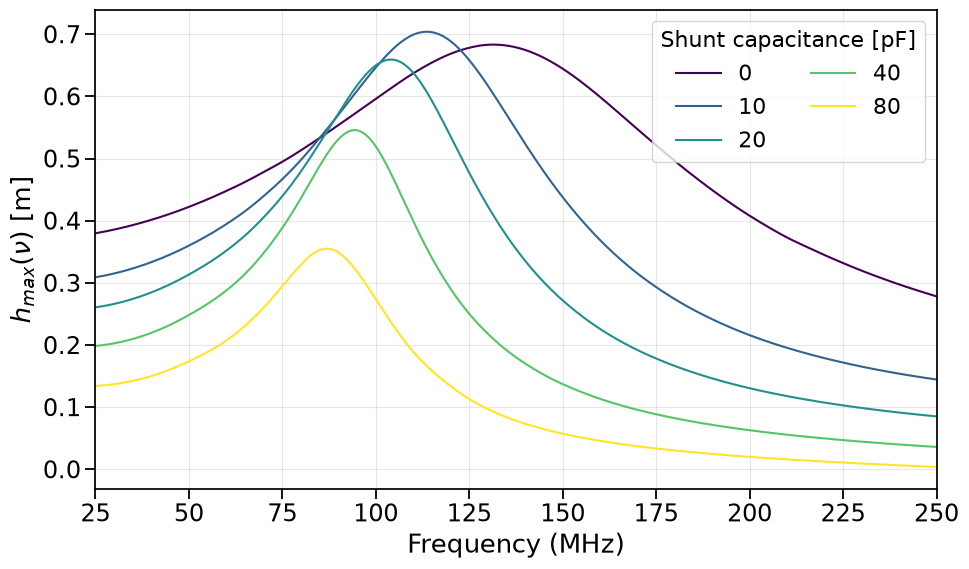}
\caption{{\bf Effect of capacitive loading on the antenna response.}
Loaded maximum effective height of Antenna 4 for various shunt capacitance values.}
\label{fig}
\end{figure}

Figure~\ref{fig} shows the effect on the maximum effective height of adding shunt capacitance to the antenna terminal. Increasing the capacitance shifts the resonance to lower frequency, decreases the Full-Width at Half-Maximum and reduces the overall response amplitude. The amount of capacitive loading depends on the antenna and receiver configuration. The disc-cone antenna capacitance ranges from 24~pF for Antenna 1 to 65~pF for Antenna 4 at 50~MHz, while the various LNA options present capacitance 4--11~pF. Different choices of calibration switches add a further 15--65~pF in some High-Z configurations. The plot covers this range of loading.

\subsection{Sky Radiation Efficiency}

Since the antenna is placed directly on the ground, the dielectric properties of the soil affect its coupling to the sky and introduce a received-power contribution from thermal emission by the soil. We characterize the relative coupling to the sky and soil using transmit-mode simulations. By reciprocity \citep{reciprocity-theorem, neiman_principle_1943}, the fraction of accepted power radiated into the sky in transmit-mode is equal to the relative coupling of the antenna to sky emission in receive-mode.

We connect a 50~$\Omega$ source to the simulated antenna and integrate the radiated power over the hemisphere of the sky to obtain $P_{\rm sky}(\nu)$. We define the sky radiation efficiency as
\begin{equation}
\eta_{\rm sky}(\nu)
=
\frac{P_{\rm sky}(\nu)}{P_{\rm acc}(\nu)},
\end{equation}
where $P_{\rm acc}$ is the power accepted by the antenna after accounting for impedance mismatch with the source. 

\begin{figure}[htbp]
    \centering
    \includegraphics[width=0.75\textwidth]{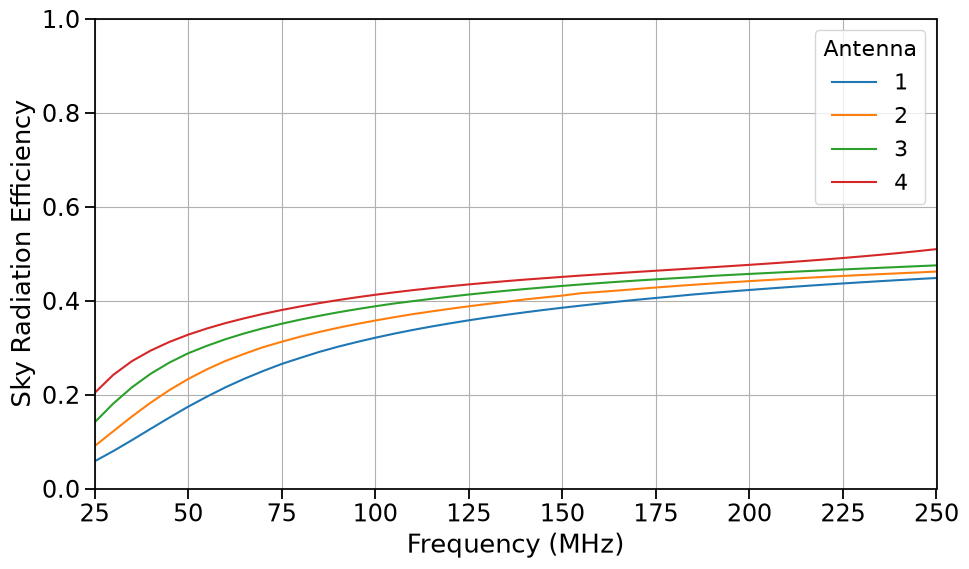}
    \caption{{\bf Sky radiation efficiency} The fraction of the power accepted by each antenna that is radiated into the sky, $\eta_{\rm sky}=P_{\rm sky}/P_{\rm acc}$, calculated using a transmitting antenna FEKO simulation.}
    \label{fig:sky_efficiency}
\end{figure}

As shown in Figure \ref{fig:sky_efficiency}, $\eta_{sky} \sim 10-50\%$ over much of the observing band, increasing gradually with frequency and becoming similar across the four antennas at higher frequencies.

The remaining fraction of accepted power, $1-\eta_{\rm sky}$, is dominated by power dissipated in the soil. About $1\%$ of $1-\eta_{\rm sky}$ occurs in the metallic antenna conductors. Since the conductor temperature is close to the soil temperature we lump these receive-mode emission contributions together as $T_{soil} (1-\eta_{\rm sky})$. We measure the soil temperature using a sensor at approximately 5 cm depth, about 2 meters from the antenna.

\section{Field test of Radials: Long Dipole on Soil}
\label{ground_test}
\begin{figure}[ht]
    \centering

    \begin{subfigure}[c]{0.48\columnwidth}
        \centering
        \includegraphics[width=\linewidth]{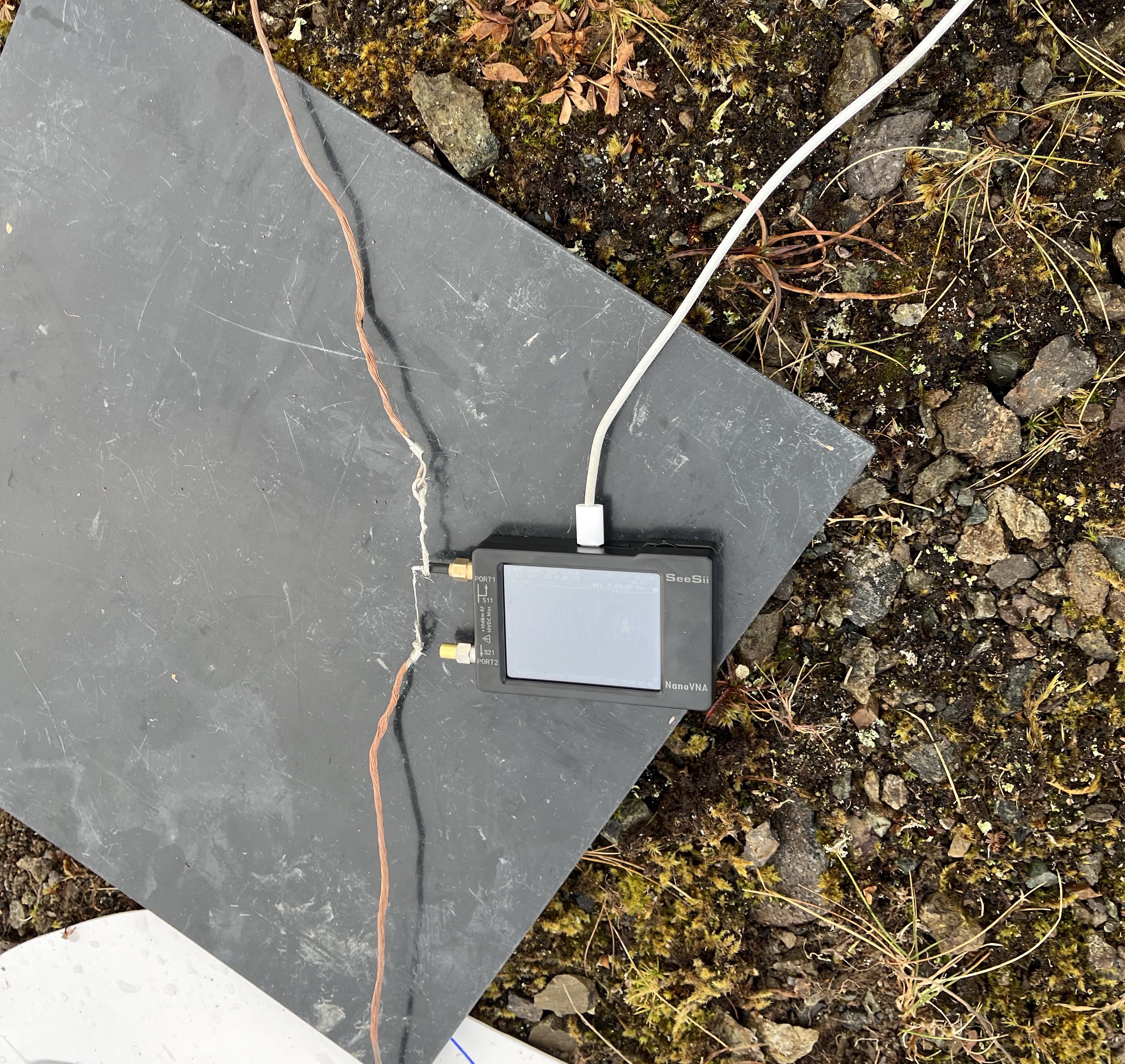}
        \caption{ The VNA at the center of the LDOS setup.}
        \label{fig:radial_setup}
    \end{subfigure}
    \hfill
    \begin{subfigure}[c]{0.48\columnwidth}
        \centering
        \includegraphics[width=\linewidth]{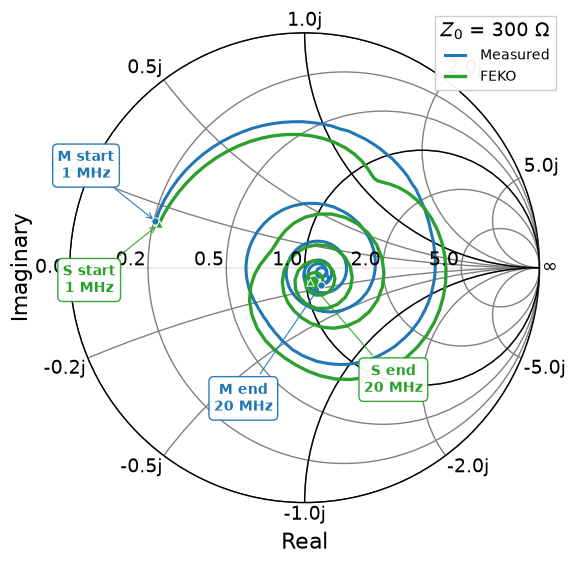}
        \caption{ Complex amplitude reflection coefficients from
        $1$--$20~\mathrm{MHz}$.}
        \label{fig:radial_smith}
    \end{subfigure}

    \caption{{\bf Long Dipole on Soil Test.} (a) Example LDOS setup at Adak, with two $40\,\mathrm{m}$ radials connected to a VNA at the center.
    (b) Measured LDOS (blue) and FEKO-simulated (green) reflection coefficients at Lunar Dry Lake, from 1 to 20 MHz.  The contracting spiral structure shows reflection from the end of the radials. The decrease of spiral radius shows the rapid increase of damping of these standing waves with frequency. Soil conductivity, soil permittivity and reference impedance are adjusted in the simulation for a close match of $\Gamma$ patterns. Standing waves are not detected above 25 MHz.}
    \label{fig:ground_test}
\end{figure}

The radial wires are effectively infinite across our observation frequency range.
We determine this using in-situ measurement of the reflection coefficient of a
simplified two-radial configuration, essentially an 80$\, m$ dipole antenna laying on the soil surface. We call this the Long-Dipole-On-Soil (LDOS) test. The results in Figure~\ref{fig:radial_smith} show reflection coefficient amplitude, which presents a characteristic spiral standing-wave pattern. Impedance minima occur when the length is near odd multiples of the half-wavelength. The radius of the spiral decreases rapidly with frequency, indicating increasing energy loss in the soil. The spiral pattern is undetectable above 20 MHz, which tells us that in the High-Z operating frequency range above 25 MHz reflected power returning from the ends of the radials can be neglected. 

The FEKO simulation reproduces the measured spiral pattern reasonably well after adjusting the soil parameters and applying an empirical scaling of the reference impedance, $Z_{\mathrm{scaled}} = 0.659 Z_{\mathrm{FEKO}}$. This adjustment reflects differences between the modeled and actual geometry, including variations in wire height above the uneven soil surface. The fitted parameters are used to reproduce the measured response rather than to independently determine the electrical properties of the soil.

For the remainder of the High-Z antenna simulations, we adopt a soil relative permittivity of $\varepsilon_r = 30$, determined by laboratory measurements of a soil sample collected at Adak. The sample was crushed and placed in a coaxial sample cell, where its dielectric properties were estimated from measured reflection and transmission coefficients. The analysis yielded $\varepsilon_r = 30.8$, with a range of $29.4$--$32.3$ obtained by varying the assumed fixture dimensions, electrical properties, and calibration delay. An in-situ soil conductivity measurements indicate surface values near $\sigma = 0.001\,\mathrm{S/m}$, which we adopted for the remaining antenna
simulations. These values provide representative inputs needed for the FEKO model, although the electrical properties of the soil may vary with location and water table depth.

\section{Calibration}
\begin{figure}[h]
    \includegraphics[width=7in]{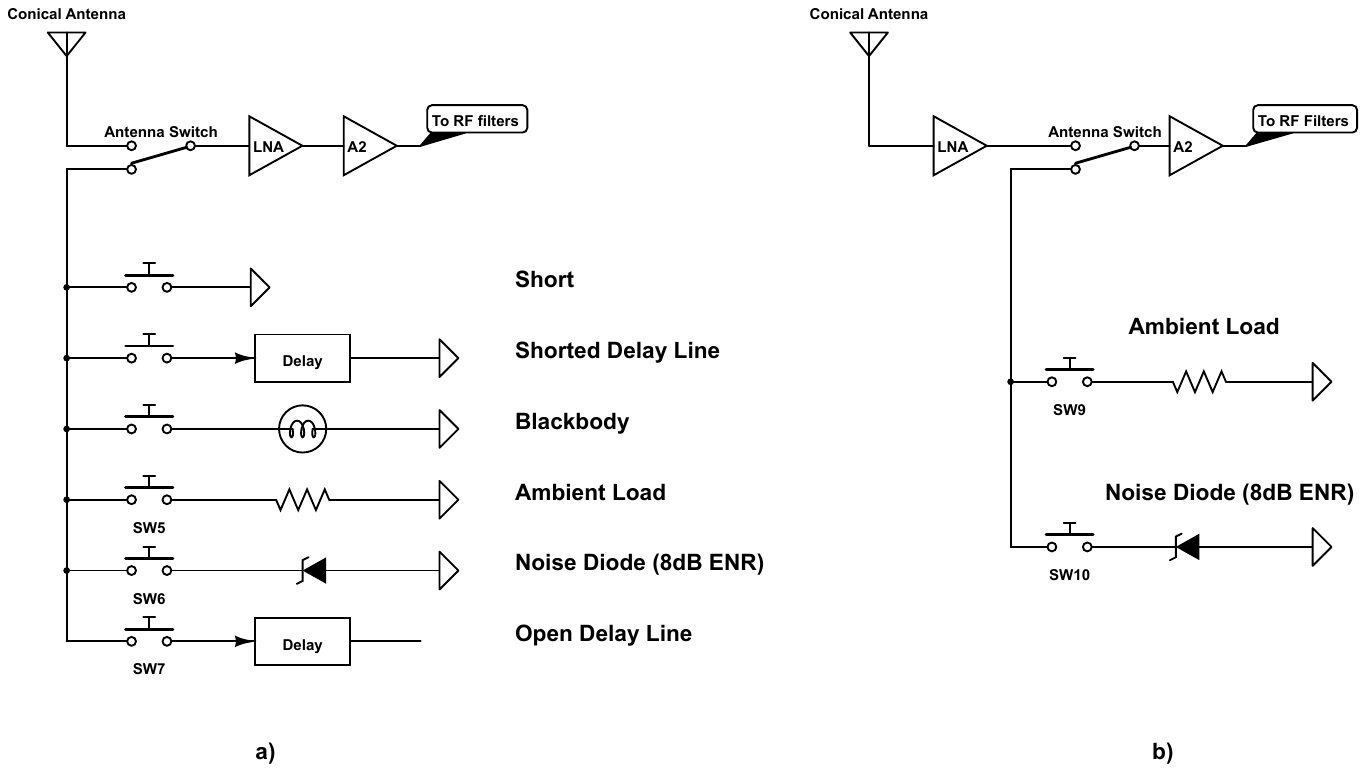}
     \caption{{\bf Calibration System} The full calibration system a) was used for most of the 2024-26 observations. The sytem includes a switch between the antenna and LNA which allows field measurement of the LNA noise emission with complex impedances. Later observations used the transfer system b) in which the antenna connection is not loaded with switch capacitance. In this case the delay-line portion of the calibration is done in the lab. This configuration provides a flatter sky response versus frequency, and more efficient coupling between the antenna and LNA.}
     \label{fig:cal_ckt}
\end{figure}

Two versions of the calibration system for High-Z are shown in Figure \ref{fig:cal_ckt}. The full calibration system a) provides in-situ measurement of the LNA noise, and presents complex impedances to the LNA. However, the switches in this system introduce substantially higher capacitive loading of the antenna than the simpler transfer system b). When this system is used in the field, the full calibration takes place in the lab.

The full calibration system has seven calibration states: Shorted, Open, Delay-line Shorted, Delay-line Open, Ambient-temperature 50$\, \Omega$ Load, Blackbody, Noise Diode. Three of these calibrators have impedance $50 \pm 1\, \Omega$, the $\sim 2000 K$ Blackbody (section \ref{sec:bb-cal}) and Noise Diode (section \ref{sec:ND}), and the 
$ \sim 280K $ ambient-temperature load. We use these to calibrate the system using the Y-factor method \cite{NF-of-radio-receivers}, allowing conversion of average FFT power spectra to $T_{50}$ units. Here the subscript 50 indicates the use of 50 ohm calibration sources. Since our antenna impedance departs substantially from $50 \, \Omega$, we additionally account for the dependence of system temperature on antenna reflection coefficient $\Gamma_{ant}$ using delay-line calibration (section \ref{sec:delay-line-cal}).

\subsection{Blackbody Calibrator} \label{sec:bb-cal}
\begin{figure}[h]
\centering
    \includegraphics[width=6in]{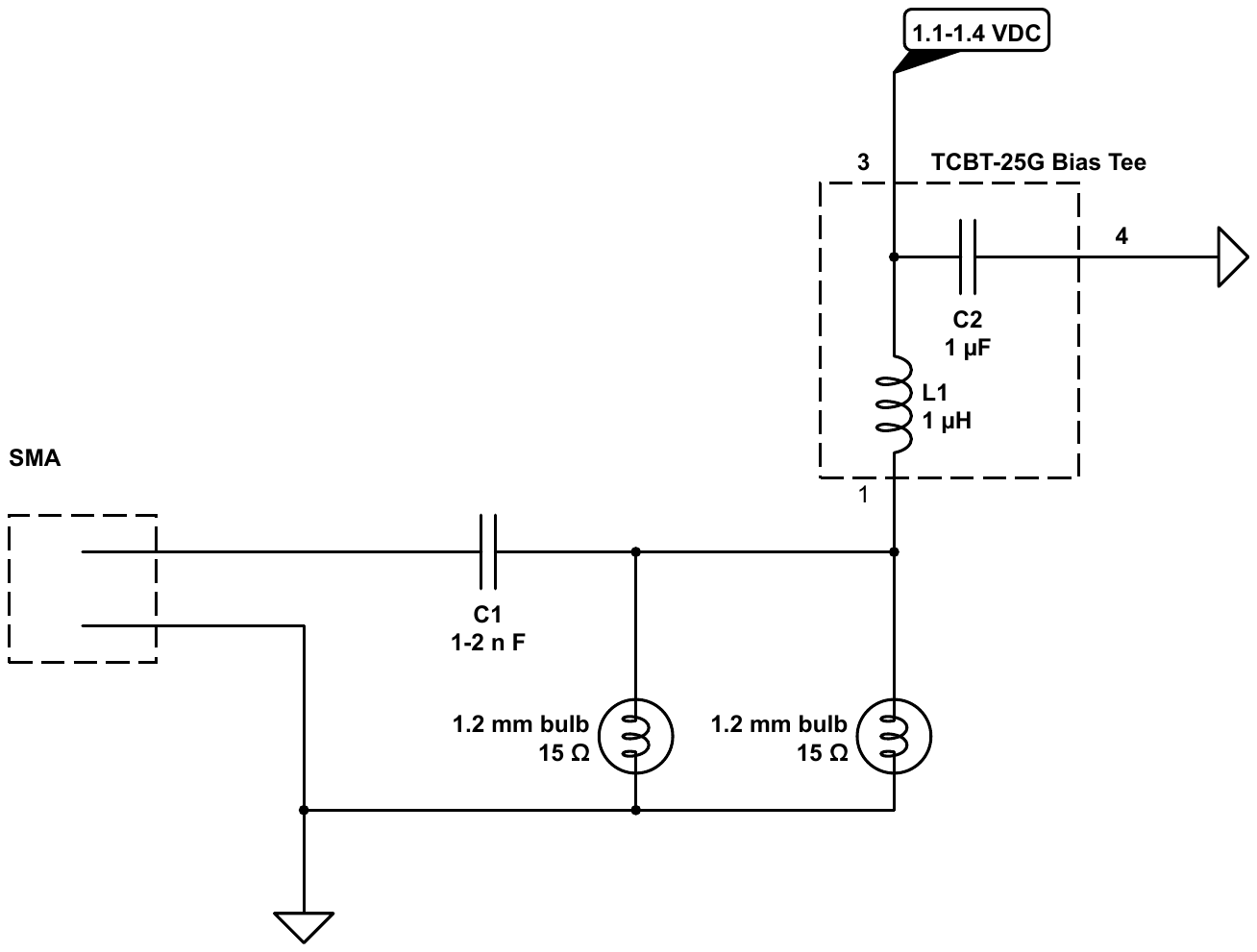}
    \caption{\bf Blackbody Calibrator Schematic} Low inductance incandescent bulbs are use as blackbody source.
    \label{fig:bb-schem}
\end{figure}
\begin{figure}[h]
    \centering
    \begin{subfigure}[b]{0.52\textwidth}
        \centering
        \includegraphics[width=\textwidth]{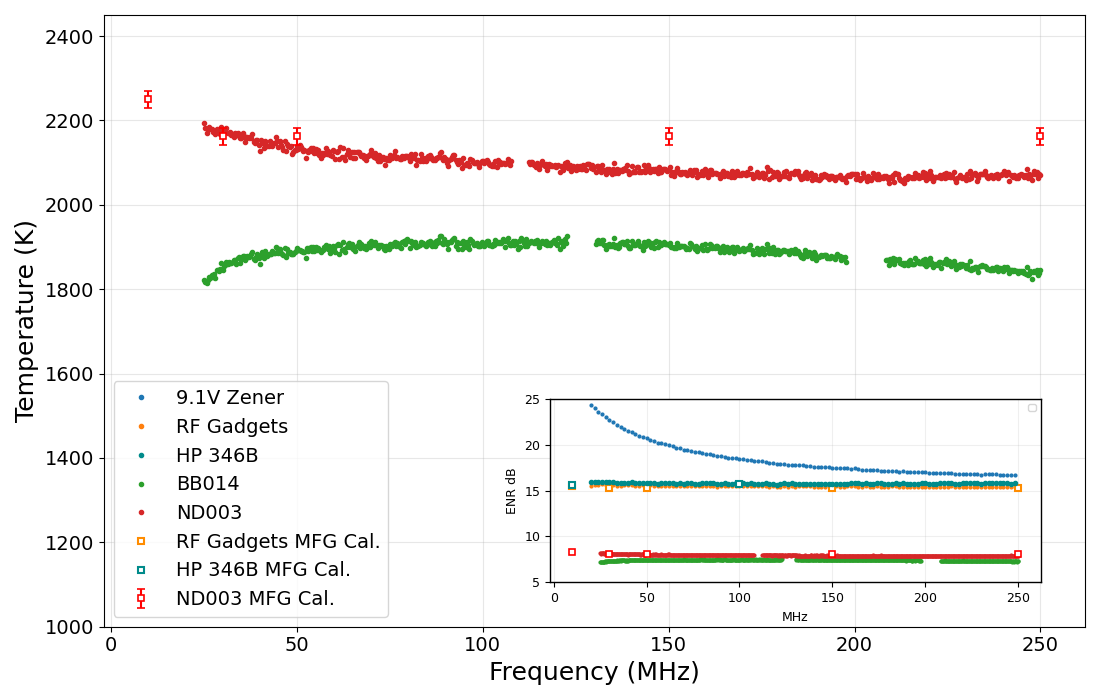}
        \caption{}
    \end{subfigure}
    \hfill 
    \begin{subfigure}[b]{0.47\textwidth}
        \centering
        \includegraphics[width=\textwidth]{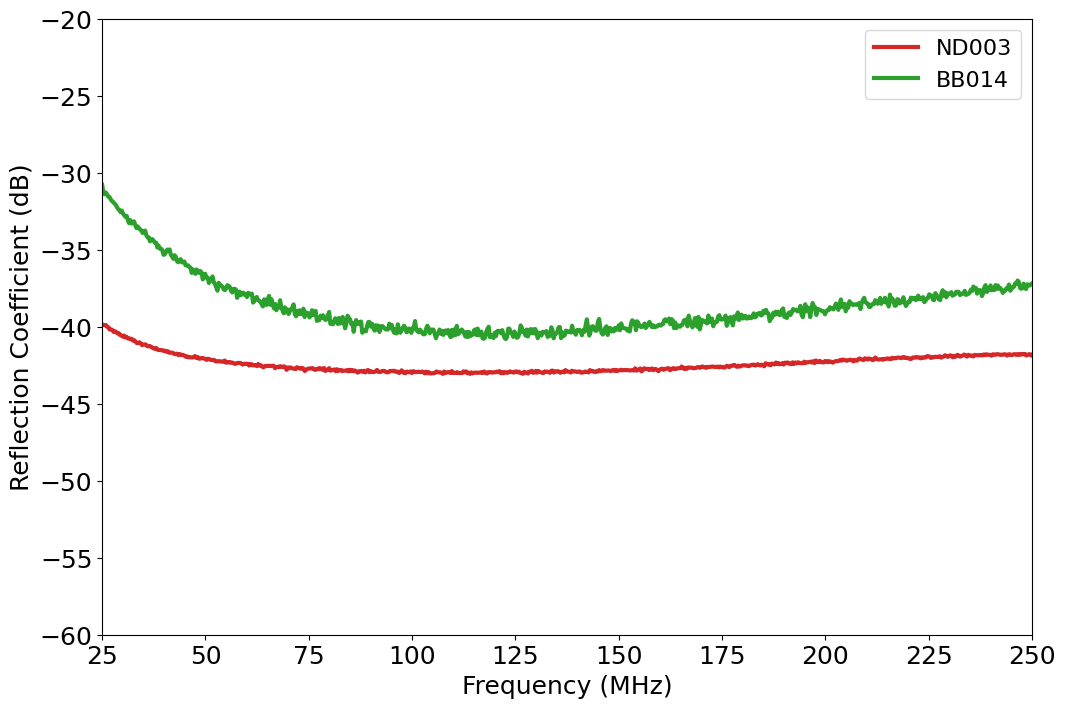}
        \caption{}
    \end{subfigure}
    \caption{{\bf Characterizations of blackbody and noise diode calibrators.}(a) Blackbody and noise diode brightness temperature. Inset: Excess Noise Ratio (ENR) for several candidate calibration sources. Points contaminated by RFI are excluded. The 9.1V Zener shown is type AZ23C9V1-7-F. The HP 346B is a lab standard calibrated noise diode, (SN:2037S01362). The RF Gadgets noise source was found on e-bay. Some noise sources were provided with  manufacturer calibrations. These values are plotted as discrete points. (b) Power reflection coefficient for blackbody and noise diode sources.}
    \label{fig:bb-spect}
\end{figure}

The blackbody calibrator consists of two 1.2 mm-diameter incandescent bulbs in parallel, each having resistance $ \sim 15 \, \Omega$ and inductance $\sim 5 \, nH$ at room temperature. A commercial bias tee, shown in Figure \ref{fig:bb-schem}, is used to provide a DC bias current which is adjusted until the resistance of the RF parallel bulb pair is 50 ohms, as measured using an Agilent Technologies E5071C VNA. RF connection to the bulb pair is made via a capacitor, selected to cancel the inductive reactance of the bulbs at a frequency near the center of the High-Z operating range. VNA measurements in Figure \ref{fig:bb-spect} show a power reflection coefficient below -30 db across this range, with a minimum below -40 db near 110 MHz.

Applying Kirchhoff's Emissivity Law \cite{Kirchhoff}, the circuit should emit as a single-mode blackbody, i.e. a Johnson noise source, with a brightness temperature within $10^{-3}$ of the filament physical temperature. We determine the filament temperature using published data for the resistivity of Tungsten \cite{Desai_resistivity_1984}, which gives around 1800 K. Measured brightness temperature spectra are shown in Figure \ref{fig:bb-spect}. Within the $\sim 5 \% $  precision of the measurement, the spectrum appears flat with a slight peak in the 100 MHz range. The next step in the program of improvement of this source will be to consider resistive loss in the bias tee. 

Incandescent bulbs eventually burn out and can change resistance as they age. We have experienced bulb failures in the field and in shipment, which may indicate that the filaments become increasingly fragile with on-time. We tested the duration of stability for the bulbs by remeasuring the RF reflection coefficient after 6 months of intermittent usage, finding less than $2\%$ change of impedance.

Individual bulb room-temperature resistance values vary from 12 to 18 ohms due to manufacturing variation. Initially, we selected low resistance bulbs, in order to provide high brightness temperature at 50 ohms. Recently, after experiencing bulb failures, we have been selecting bulbs with higher room-temperature resistance. These achieve $50 \, \Omega$ resistance at a lower temperature and may provide greater longevity.

Incandescent bulbs have previously been used as multi-mode calibrators for infrared spectroscopy \cite{sakuma_radiometric_1993} and absolute radiometry \cite{chernin_high-temperature_1997}. We found an early demonstration of a tungsten filament lamp as a noise source coupled to a $50 \, \Omega$ RF output \cite{BB-60s}. This produced an ENR of 8.7 dB at a center frequency of 147 MHz but no wideband performance was shown. EDGES Memo 082 \cite{EDGES-memo} also presents an incandescent bulb as an antenna simulator for sky noise, but the filament becomes a poorly matched source above 1000 K. As shown in Figure \ref{fig:bb-spect}b, our design provides $< 0.1 \% $ reflection across three octaves.

\subsection{Noise Diode} \label{sec:ND}
We use a noise source modified from a commercially available unit, which includes on its printed circuit board a 10 db pi-section resistive attenuator. We replaced these surface mount components, increasing the attenuation to 17 db, thereby decreasing the nominal Effective Noise Ratio (ENR) from 15 db to 8 db, which brings the Noise Diode brightness in line with the brightness of the Blackbody. 

The measured brightness spectrum for the Noise Diode, shown in Figure \ref{fig:bb-spect}a, has a slight red tilt, which is common for diode noise sources in this frequency range. An avalanche diode produces a flat spectrum only if the individual shot-noise current impulses occur at random. Correlation of current pulses will tend to produce a red spectrum, and this is one of our motivations for building the incandescent bulb blackbody. However, our tests of this particular noise diode show that it provides a very smooth spectrum, comparable in spectral flatness to our blackbody source. 

\subsection{Laboratory Delay Line Tests} \label{sec:delay-line-cal}

\begin{figure}[htbp]
    \centering
    \begin{subfigure}[b]{0.57\textwidth}
    \centering
    \includegraphics[width=\textwidth]{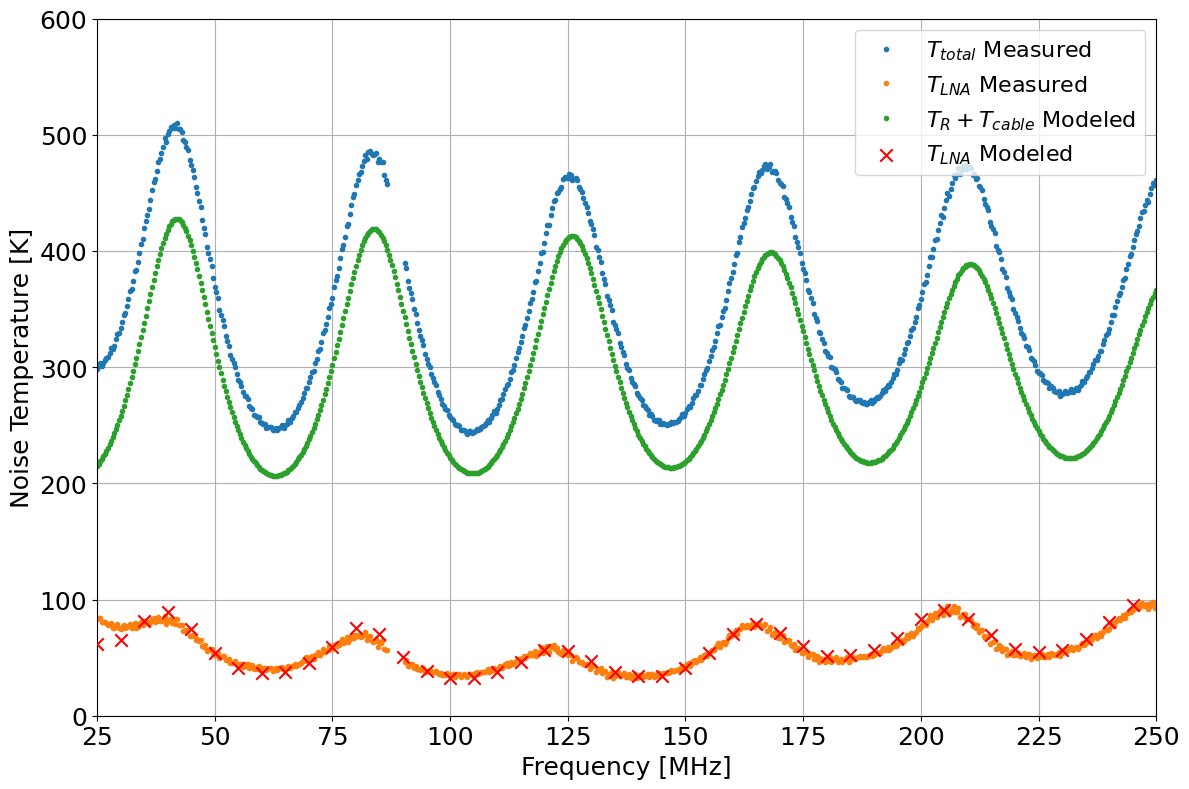}
    \caption{}
    \end{subfigure}
    \begin{subfigure}[b]{0.42\textwidth}
    \centering
    \includegraphics[width=\textwidth]{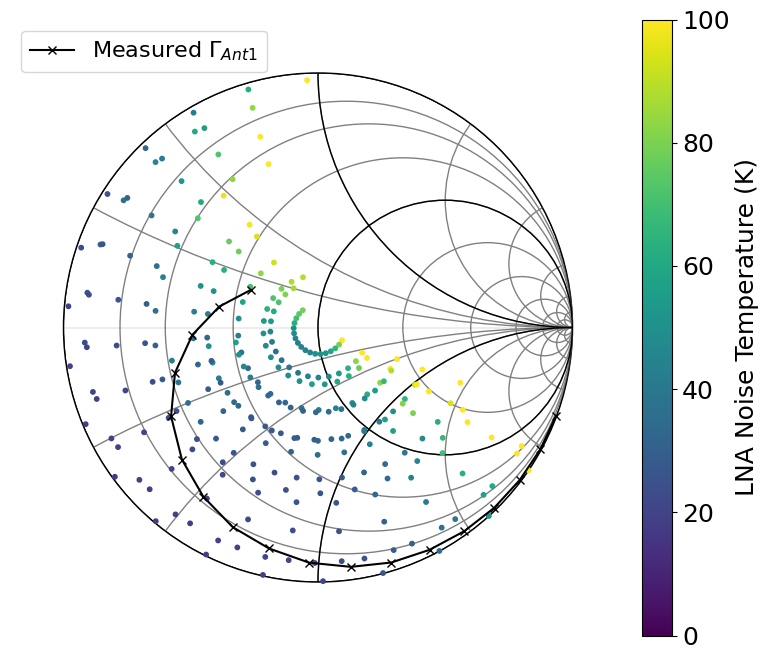}
    \caption{}
    \end{subfigure}
    \caption{\textbf{Laboratory Delay Line Tests.} (a) Noise spectra from a 244-cm delay line terminated with 75$\, \Omega$, measured at the LNA input. Shown are measured total noise (blue), modeled noise from the terminating $75\, \Omega$ with a lossy delay line (green), and the difference, the LNA contribution $T_{LNA}$ (orange). Estimates of  $T_{LNA}$, separately derived from meaurements with the $75\, \Omega$ directly connected to the LNA, are presented in red crosses. Measurement points contaminated by RFI are excluded. All devices are at physical temperature $T_0=298 \, K$. (b). A map of LNA noise with different $\Gamma(f)$, measured every 10 MHz from 25 to 245 MHz. This is constructed with LNA noise measurements of fifteen sets of differently terminated delay-lines. Every arc of colored dots represents LNA noise temperature measurements for one terminated delay line. The black curve shows the measured voltage reflection coefficient $\Gamma_{ant1}$ for antenna 1 at Adak Island, Alaska. By interpolating the set of delay line meaurements we can determine the LNA noise when presented with the antenna reflection coefficient, as plotted in Figure \ref{fig:LNA-gain-noise}. RFI at 88 MHz has been excised.}
    \label{fig:multiple-reflect-lna-noise}
\end{figure}

To determine the LNA noise, including the effect of multiple reflections between the antenna and LNA, we connect the LNA input to a set of 50 ohm delay line cables with various termination impedances, in the laboratory, and measure the resulting noise spectra, as described by \cite{Navros2022}. 

Measured reflection coefficients for antenna 1 ($\Gamma_{ant1}$) are presented as the black curve in Figure \ref{fig:multiple-reflect-lna-noise}b. Also shown as colored dots are a set of reflection coefficients measured in the laboratory using delay lines terminated with mis-matched resistors. This set covers the same region of $\Gamma$ as the antenna allowing the terminated cables to serve a surrogates for the antenna.

To explain our method for estimation of LNA noise we describe one particular laboratory measurement in detail. The example, presented in Figure \ref{fig:multiple-reflect-lna-noise}a, uses a 244 cm cable terminated with 75 ohms. This is attached to the input of the LNA under test, and the output noise spectrum is measured with a Siglent SSA 3021X spectrum analyzer. The LNA/Spectrum Analyzer system gain is first measured using a 10 cm cable and 50 ohm load at 297 K and 77K: noise spectra presented are in $T_{50}$ units. The top  (blue) curve $T_{total}$ is the measured noise at the LNA input, which we model as the sum of three contributions: $T_R$; Johnson noise of the terminator, processed by multiple reflections between the LNA and the terminator, $T_{cable}$; emission due to cable loss, multiply reflected, and $T_{LNA}$; emitted LNA noise, multiply reflected. 

Since both the cable and terminator are at room temperature we combine the $T_{cable}$ and $T_R$ terms. We measure the complex impedance of the combination and then calculate the complex impedance Johnson noise (green curve) \cite{pozar_microwave_2012}. We subtract this from $T_{total}$ to leave $T_{LNA}$ (orange). 

The terminated-cable spectra show resonance peaks, periodic in frequency, due to standing waves in the long delay line. In our model these resonances  are described by a multiple reflection factor that takes into account the attenuation and phase change as the waves undergo multiple reflections \cite{pozar_microwave_2012, Navros2022, price_measuring_2023}. 

As a cross check we measure the LNA noise with the 75 ohm termination connected directly to the LNA, which eliminates the resonance peaks. We then apply the multiple refection model to this zero-delay noise and calculate noise spectrum with the cable length increased in the model to 244 cm, resulting in a prediction for $T_{LNA}$ shown as (red) crosses in Figure \ref{fig:multiple-reflect-lna-noise}a. The two estimates of $T_{LNA}$ agree at most frequencies within a few Kelvin, with a small discrepancy appearing at 25 MHz due to the limited gain of our LNA.

\subsection{LNA Noise}
We create a noise map, shown in Figure \ref{fig:multiple-reflect-lna-noise}b, of $T_{LNA}$ as a function of $\Gamma$ by repeating the measurement procedure outlined in the previous section for a set of delay-line lengths and terminator resistances. We select terminating resistor values to provide $|\Gamma|$ values in increments of 0.1 over the range [0, 1]. We select delay line lengths to provide a phase shift spectrum that approximately matches the phase of $\Gamma_{ant1}$. 

\begin{figure}[htbp]
    \centering
    \includegraphics[width=0.8\linewidth]{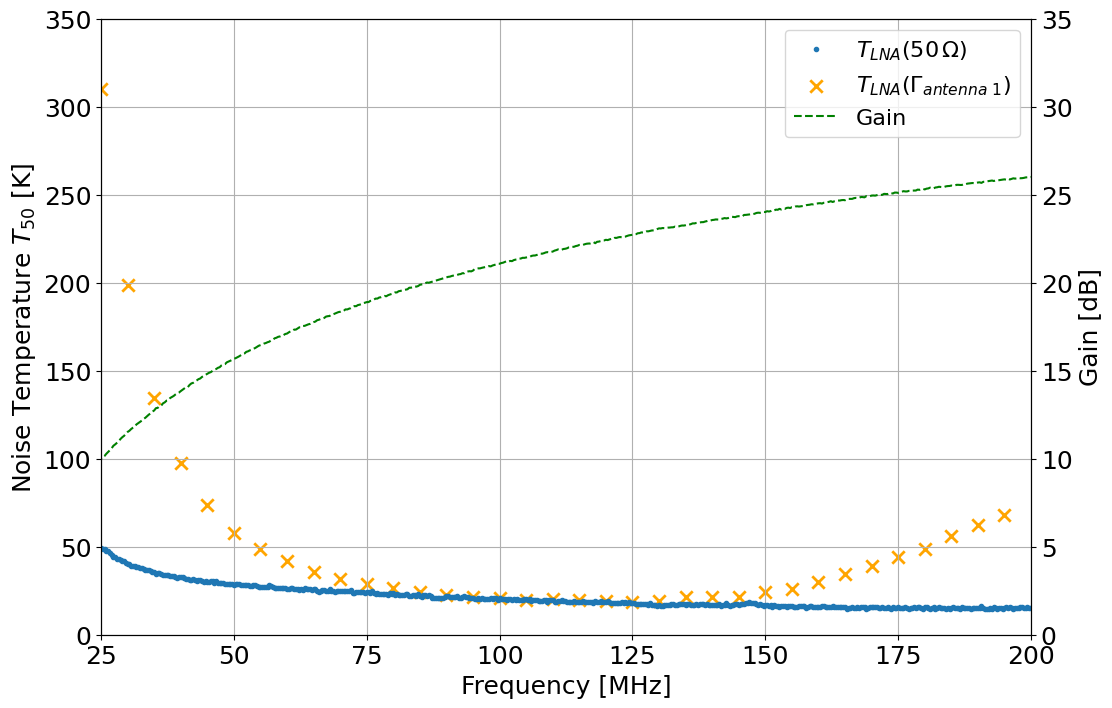}
    \caption{{\bf Characteristics of QPL9547-based LNA.} Gain of the LNA, measured using an Agilent Technologies E5071C VNA, is shown as green dashed line. Measured noise temperature is presented with 50 termination at the LNA input (blue), obtained using a liquid-nitrogen-cooled (77$\, K$) load and an ambient-temperature (297$\, K$) load. Interpolating delay-line noise meaurements, we obtain LNA noise $T_{LNA}$ (orange x) when presented with the measured $\Gamma$ for Antenna 1. RFI at 88 and 145 MHz has been excised.}
    \label{fig:LNA-gain-noise}
\end{figure}
We interpolate \cite{lna-noise-independence} the noise map dataset to derive $T_{LNA}(\Gamma_{ant1})$, shown as yellow crosses in Figure \ref{fig:LNA-gain-noise}. The antenna-connected LNA noise has a minimum of about 25 K with increases above the 50 $\Omega$ noise at both ends of the spectrum. The low frequency excess is due to current noise interacting with the high impedance of the antenna. The excess at high frequencies is due to the wing of the antenna quarter-wave resonance. Overall, the noise spectrum is smoothly varying with frequency, so any residuals of this noise not removed by calibration can be modeled and removed using a low order polynomial.

\section{LNA Circuit}

\begin{figure}
    \centering
    \includegraphics[width=0.6\linewidth]{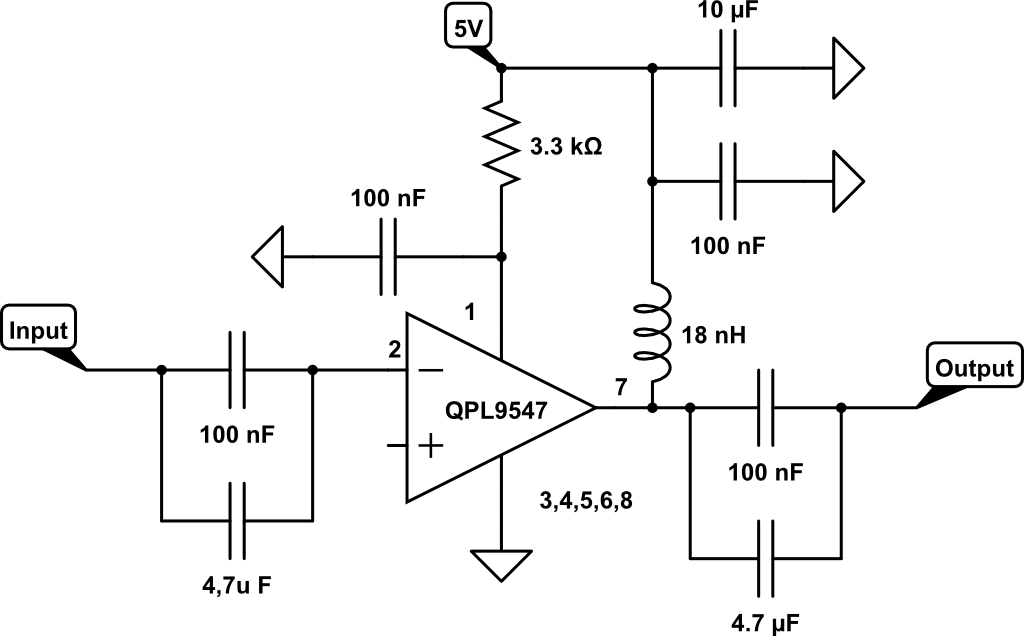}
     \caption{{\bf Schematic Diagram of the Low Noise Amplifier.} The DC bias inductor is used to heavily load the output producing a high input impedance.}\label{fig:lna_schem}
\end{figure}

Most Low Noise Amplifier integrated circuits are designed to operate with 50 to 75 ohm input and output impedance, however, we need an LNA with substantially higher input impedance. Lab tests of this type of LNA (Pseudomorphic High Electron Mobility Field Effect Transistors), over many years, have shown a generic inverse relationship between the load impedance presented to the LNA output and impedance at the input terminal. We therefore heavily load the LNA output to produce the required high input impedance. Since high input impedance is needed only at low frequencies, the output loading is provided by the 18 nH DC bias inductor, shown in Figure \ref{fig:lna_schem}, which has reactance 2.8 $\Omega$ at 25 MHz. This provides input parallel resistance 3200 $\Omega$ at 25 MHz. The output loading has little effect on the parallel input capacitance but reduces the gain at low frequencies as seen in Figure \ref{fig:LNA-gain-noise}.

\section{Sites}

The High-Z instrument has been in development since 2016. The entire system weighs about 100 kg and can be set up in a few days.  This allows us to repeatedly field-test and improve the instrument over time, and we have deployed a wide range of previous versions to radio-quiet sites including Green Bank WV (2016, 2019), The Algonquin Radio Observatory (2018), Karoo South Africa (2018, 2019), Maniquagan QE (2020, 2021), Lunar Dry Lake NV (2024, 2025) and Adak AK (2025,2026). Site selection involves many factors, including man-made Radio Frequency Interference, available electrical power and housing, and travel costs. We prefer sites without AC power. This reduces the density of local Radio Frequency Interference (RFI) sources, but requires battery-powered operation. We describe two of our preferred sites below.

\subsection{Lunar Dry Lake Nevada}

We carried out two-week-duration observing sessions at Lunar Dry Lake, NV (Lat. 39.396465 N, Long -115.982472 , Elev. 1750 m) four times in 2024 and 2025.  The  2 km by 4 km dry lakebed slopes less than 0.1 degree, and is free of vegetation. Volcanic peaks rise several hundred meters surrounding the site, which forces cell-phone or FM-band emissions to diffract as they propagation to our antenna. The site is over 400 km from the three nearest metropolitan areas, Salt Lake City UT, Reno NV and Las Vegas NV. 

RFI outlier spectra are presented in Figure \ref{fig:RFI_comp}, which shows the intensity of all four sigma positive outliers. FM-band (88-108 MHz) RFI is within the linear response range of our spectrometer, except for occasional strong meteor-scatter events. During the day, the Maximum Usable Frequency was occasionally higher than our 25 high-pass band edge. This allows F-layer skip propagation of $\sim$ 27 MHz Citzens-Band (CB) emissions from large areas of the western United States to reach the antenna, occasionally exceeding the linear range of our spectrometer.  To reduce these day-time overloads we experimented with the addition of a 35 MHz high-pass filter, which was effective. However, we chose to use this filter sparingly. With the 25 MHz band edge, occasional daytime overloads do occur, and that data must be excised, but we retain the full three octave frequency range for night-time data. As the minimum of solar cycle 25 approaches in 2031, these 27 MHz propagation events will be less common.

The lakebed soil is fine silt, dried to hard clay: we used chisels and drills to carve the cavity for the first-stage receiver. The site has annual rainfall of about 5 inches and the northeast corner of the lakebed, 2 km from our antenna location was occasionally muddy due to rainfall during the previous month. This indicates there may be more moisture in layers below the antenna than at the surface.  Measured soil conductivity was $1.1 \pm 0.1$ mS/cm. 

Clear skies prevail at this high-desert site, resulting in large amplitude diurnal variations of temperature. Records of temperature for our buried first-stage receiver typical show day-night temperature variations of 25 C. The air temperature exceeds 40 C on summer days, making cooling the spectrometer a challenge.

The nearest airports with scheduled commercial flights are in Reno NV or Las Vegas NV, with many more flight options at Las Vegas. Driving time is about four hours by car from Las Vegas to the site, all on paved roads except for the last 10 miles of gravel road. The nearest hotels are in Tonopah NV. Driving time from Tonopah to the site is 1.2 hours.

The Lunar Dry Lake site is easily accessible and offers wide regions of the time-frequency space free of RFI. The FM band is not usable at this site. Overloads are rare at this site, especially at night, making the site a good choice for instrument testing.

\subsection{Adak Alaska}
We carried out two-week-duration observing sessions on Adak Island, AK (Lat. 51.941881, Long. -176.599492, Elev. 25 m.) beginning December 2025 and March 2026. The site \cite{Cappallo2025_EDGES470} is extremely wet with rainfall that occurs every few days. During our time on-site, the depth of the water table varied from 5 to 10 cm. The island terrain is hilly to mountainous, making it difficult to identify flat well-drained areas away from the town.  The area we selected was previously used as an airstrip then repurposed as a site for a large radio direction finding antenna, so it has been graded flat and covered with 5 cm-sized crushed rock. Measured soil conductivity was less than 0.04 mS/cm. 

The site is usually cloudy and the temperature is always close to the surrounding ocean temperature. This, combined with the high water table provides temperature stability. Measured diurnal temperature variations in the first-stage receiver were typically 1-2C. 

\begin{figure}[htbp]
    \centering

    \begin{minipage}{0.48\textwidth}
        \centering
        \includegraphics[width=\linewidth]{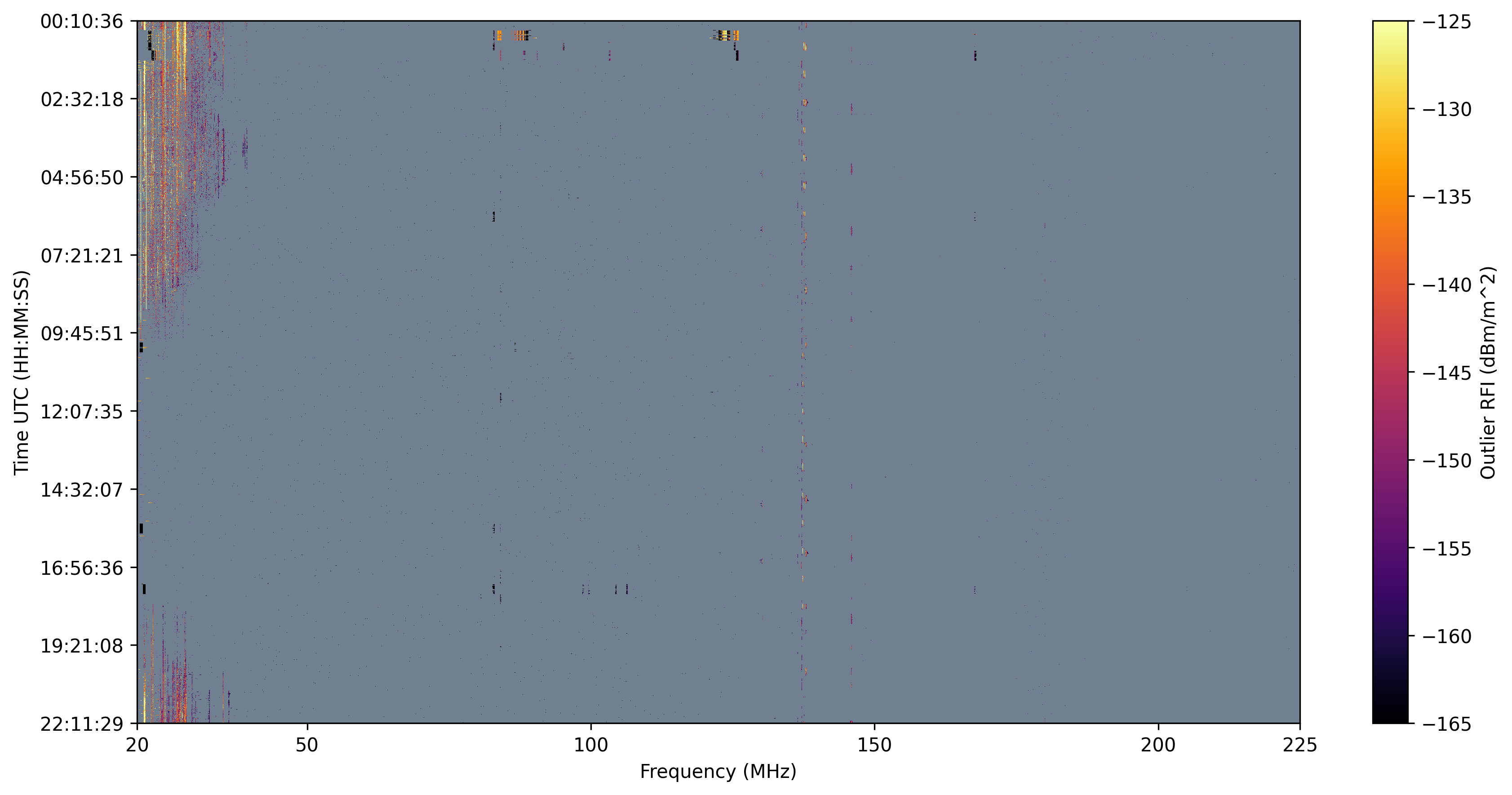}
        \\(a) First plot
    \end{minipage}
    \hfill
    \begin{minipage}{0.48\textwidth}
        \centering
        \includegraphics[width=\linewidth]{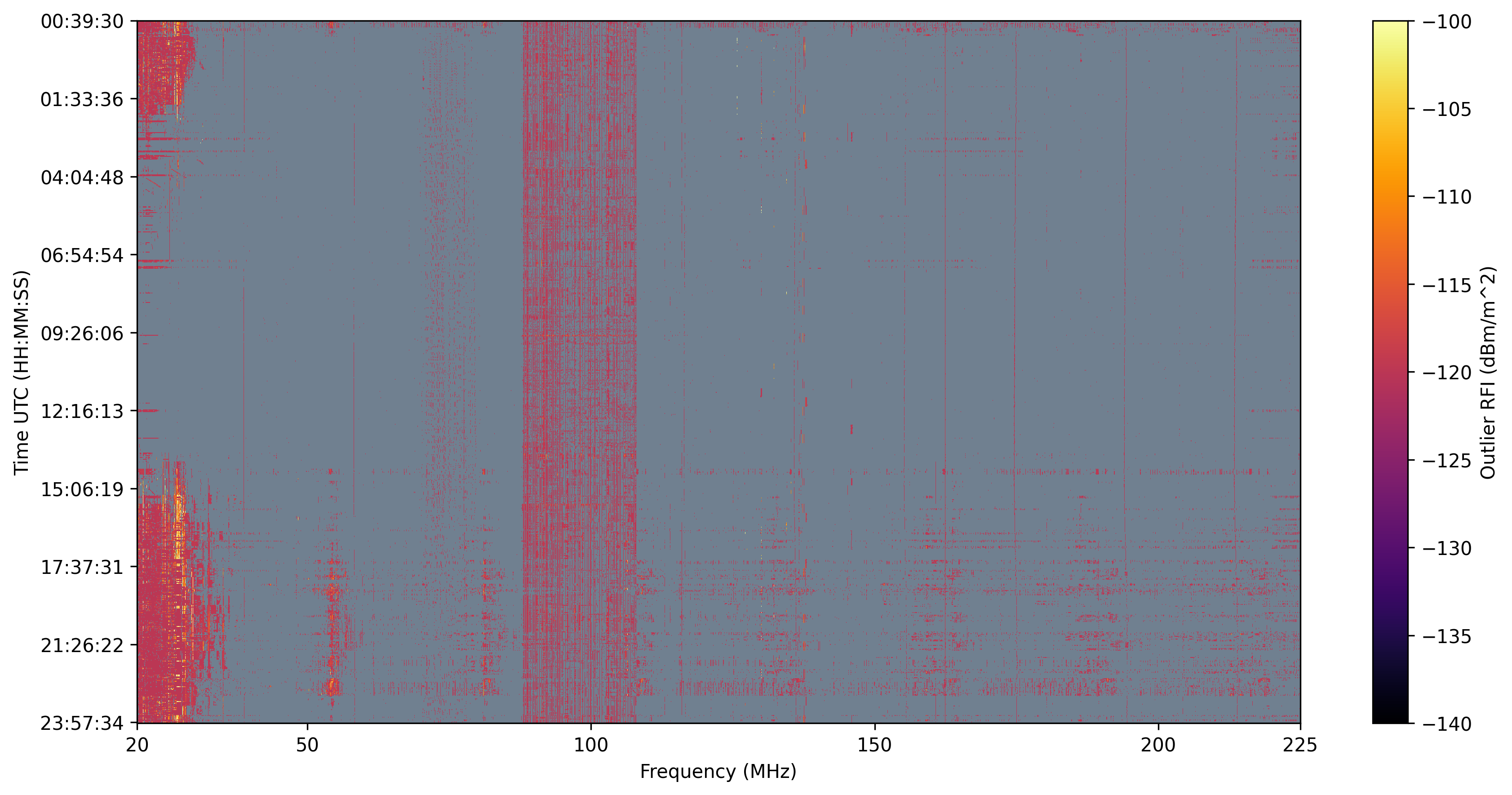}
        \\(b) Second plot
    \end{minipage}

    \caption{{\bf RFI Intensity at Adak AK (left) and Lunar Dry Lake NV (right).} Data with 25 kHz resolution is tested to find four sigma positive outliers within 1 MHz wide regions using a Savitzky-Golay Filter. The intensity during these events is shown. UTC is 9 hours ahead of Adak local time (HST) and 7 hours ahead of Nevada local time. Both panels show HF-band RFI in the 20MHz-35MHz range from about 11 am to 11 pm local time. The HF intensities are lower at Adak. In the FM band 88-108 MHz, occupancy is over 50 \% at Lunar Dry Lake, but less than 1 \% at Adak.  Both sites exhibit interference from satellites in the 140-160 MHz range. 
    }
    \label{fig:RFI_comp}
\end{figure}

RFI outlier spectra are presented in Figure \ref{fig:RFI_comp}. The FM band is almost completely free of RFI at Adak, apart from occasional meteor-scatter events. HF-band RFI is also substantially lower than at Lunar Dry Lake. Operating with the highpass edge set at 25 MHz, there were only a few days when HF RFI occasionally reached the overload level. Moving the highpass edge to 35 MHz, or observing further from the maximum of the 11 year solar cycle should further reduce the overload occurance rate.

We plan to continue to use primarily the Adak site for cosmological observations, reserving Lunar Dry Lake for instrument testing.

\begin{figure}
\centering
    \includegraphics[width=7in]{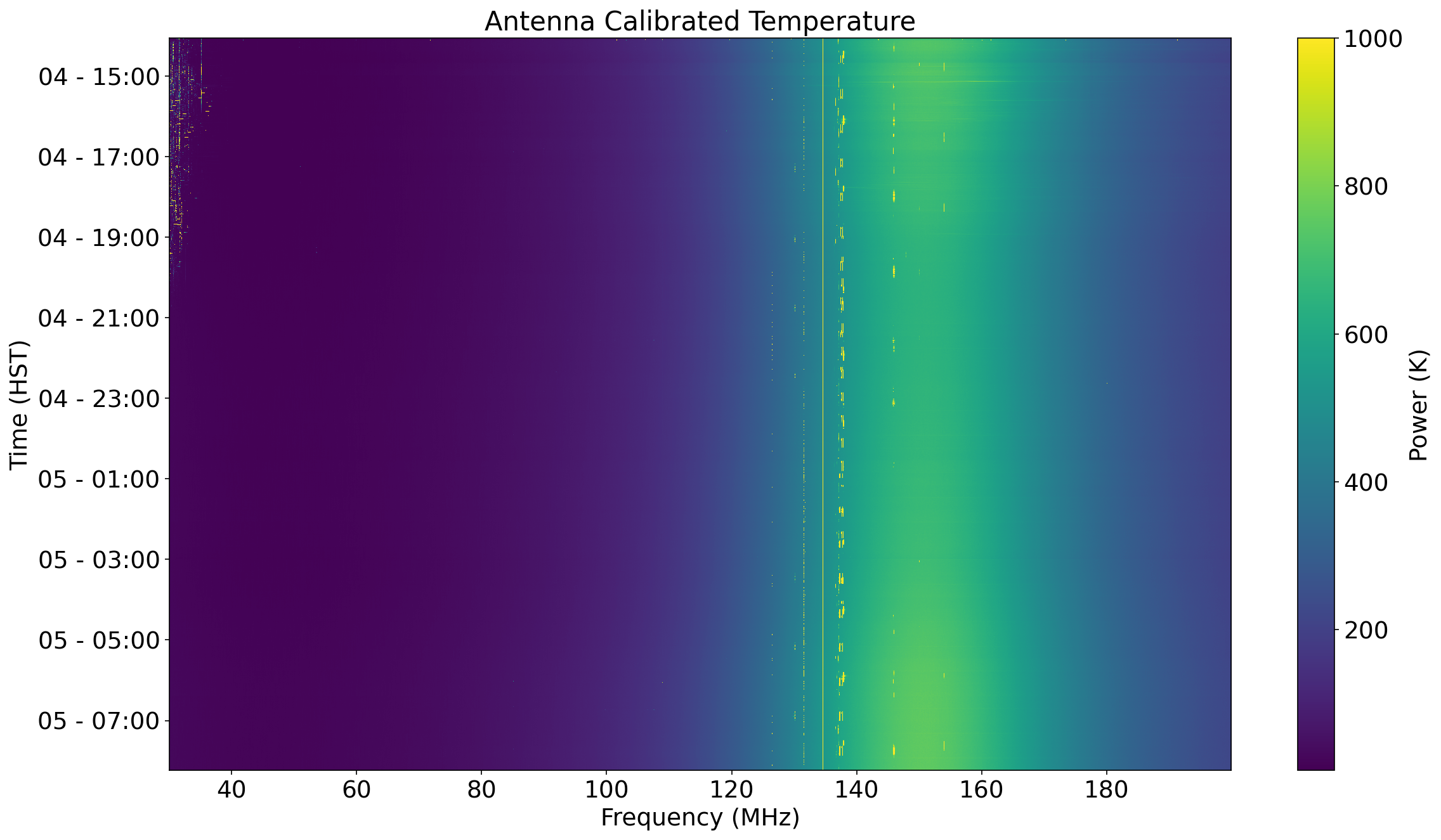}
     \caption{ {\bf Sky Antenna Temperature.} Calibrated antenna temperature for one day of observing on Adak Island, Alaska.}\label{fig:sky_data}
\end{figure}

\begin{figure}[htbp]
    \centering
    \begin{subfigure}[b]{0.48\textwidth}
        \centering
        \includegraphics[
        width=\linewidth,
        trim=10 250 10 70,
        clip]{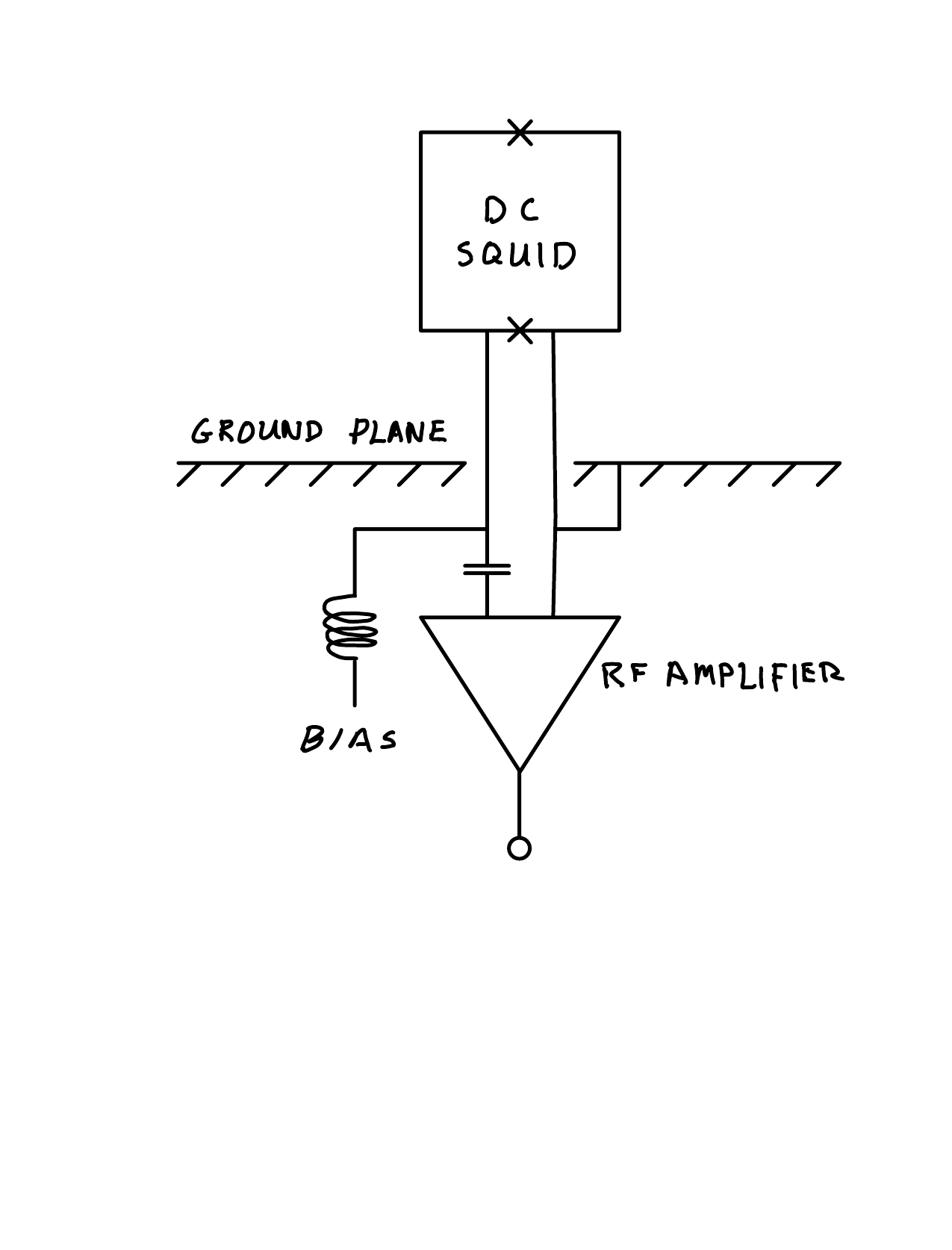}
        \caption{DC SQUID antenna concept.}
        \label{fig:squid_concept}
    \end{subfigure}
    \hfill
    \begin{subfigure}[b]{0.48\textwidth}
        \centering
        \includegraphics[
        width=\linewidth,
        trim=10 50 10 10,
        clip
        ]{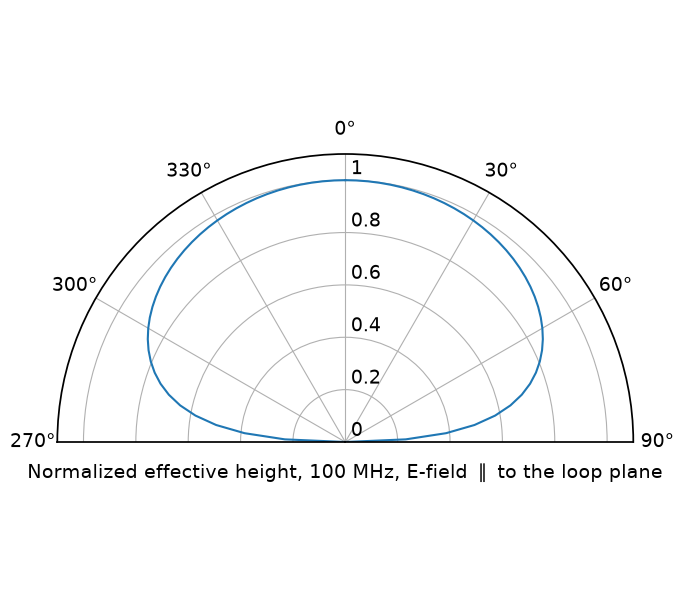}
        \caption{Simulated antenna pattern at 100 MHz.}
        \label{fig:squid_beam}
    \end{subfigure}

    \caption{{\bf Magnetic Field Antenna Concept.}
    (a) A DC SQUID can be used to detect the magnetic field of
    arriving radiation. Because SQUID amplifiers can provide noise
    temperatures below 1 mK, the sensing coil can be made much
    smaller than systems using E-field antennas, allowing the
    DC response to extend in frequency above 200 MHz.
    (b) Simulated normalized effective height at 100 MHz with the electric field parallel to the loop's plane, illustrating the angular response of the antenna.}
    \label{fig:squid}
\end{figure}
\medskip

\section{Data Sample}
Figure \ref{fig:sky_data} shows calibrated $T_{50} $ sky antenna temperatures recorded at Adak with antenna 4. The broad antenna resonance peak, centered near 150 MHz appears as a wide bright vertical stripe. This shows Galactic emission, processed by the antenna pattern $h(\theta,\phi,\nu)$. The antenna temperature varies with time as the Earth turns, since this changes the elevation angle of the Galactic Plane.

\section{Magnetic Field Antenna Alternative}
\label{app:squid}
The disc-cone antenna geometry described above is sensitive to the Electric field of the arriving waves. Since EM waves also consist of Magnetic fields we consider an alternative design: a DC-sensitive, multi-octave Magnetic field antenna.

The conceptual design, illustrated in Figure \ref{fig:squid}, incorporates a DC Superconducting QUantum Interference Device (SQUID) with a centimeter-sized superconducting loop used as a receiving antenna. The small loop provides an achromatic antenna pattern with an effective area that is frequency-independent across multiple octaves. The azimuthal response has a dipole pattern, but two crossed SQUID loops oriented N-S and E-W could be employed, with power measurements combined to produce a pattern uniform in azimuth. A FEKO-simulated polar pattern is presented in Figure \ref{fig:squid_beam} 

A DC SQUID system, based on High-Tc superconductors has been used in the field to measure magnetic fields up to 30 kHz \cite{5696416} for geophysics applications. Modification of such systems to bring out, rather than eliminate, magnetic flux variations from 25 to 250 MHz may allow cosmological observations with frequency independent response and very low amplifier noise.

\section{Discussion}

Because electrically short vertical antennas respond to DC electric fields, they provide multi-octave frequency-independent effective height at low frequencies.  When exposed to uniform blackbody radiation the variance of the open circuit voltage at the antenna terminal is proportional to the height of the antenna squared, the blackbody temperature, and frequency squared. This $\Delta V_{\mathrm{oc}}^2 \propto \nu^2$ response nearly cancels the Galactic synchrotron brightness spectrum $T_{gal} \sim \nu ^{-2.5}$ substantially flattening measured sky-brightness spectra.
    
The antenna response exhibits a broad resonance peak as the physical height approaches  $ \lambda/4$. The wings of this peak are so extended that the antenna would need to be shorter than $\lambda/20$  to achieve 10 \% flatness.  Using the LNA we tested, which has noise temperatures as low as 25K, an antenna this small would have an amplifier noise contribution greater than the sky temperature. 

Since the resonance shape is broad and smooth, our strategy is to allow this variation of gain into our three octave range. For antenna 1, only the sloping low-side wing of the resonance is in-band, but for antenna 4 the entire resonance is in-band. Using scaled antennas we will determine the generic shape of this response function using the Galactic synchrotron emission as a common source \cite{Voytek:2013nua}. Spectral features that remain fixed in frequency across the four spectra may be attributable to spectral structure in the all-sky Cosmic Background. 

Soil absorption reduces the efficiency of antennas placed at the surface, and this attenuation is strongest near the horizon. The polar antenna pattern for the High-Z Disc-cone in Figure \ref{fig:combined_antenna} and the pattern for the Magnetic field antenna in Figure \ref{fig:squid_beam} both show this decreasing response at low elevation angles. In simulation, when we replace realistic soil properties with perfect ground, the maximum response occurs at the horizon, identifying soil loss as the source of the attenuation. This inefficiency is likely a factor for all 21-cm global signal experiments at the Earth's surface.

SQUID magnetometers offer a much larger margin between the sky brightness temperature and the amplifier noise temperature than the current High-Z design. A superconducting magnetic antenna can therefore be physically smaller than the current disc-cone antennas, avoiding the quarter-wave resonance seen with the High-Z system. SQUID-based Magnetic antennas are a promising area for future development of quiet multi-octave sky-brightness spectrometers.

\section{Conclusion} 
Attempts to measure the 21-cm-induced spectral distortion of the CMB spectrum due to stellar UV emission are limited by systematic errors rather than random noise. Convincing detection of this first-stars absorption feature will therefore likely require multiple detections, by distinct groups, using a variety of techniques. Our development of a set of self-similar intentionally mis-matched multi-octave antennas offers systematic errors that can differ substantially from systems with matched antennas, providing a novel method to search for Cosmic Dawn. 

\section*{Acknowledgments}

We Thank Ue Li Pen, Kevin Bandura, Peter Timbie, Cynthia Chiang, Jon Sievers and Eamon Egan for helpful suggestions; Dmitri Holosi and Jim Picard for logistics; Tammy Weidenhamer, Lizzi Moore, Tate Russel for logistics at Adak, Alaska; Paul La Plante for logistics at Nevada. We thank Leonard Cheng and Sebastion Gamboa who worked on electronics; Myles Sherman, Miriam Marino, and Pearl Lee who helped with antenna simulations. Peter Timbie helped with laboratory measurements of a SQUID magnetometer. We thank the staff of Green Bank Observatory, Algonquin Radio Observatory, SARAO, Uapishka Research Station, UNLV and Aleutian Outfitters for assistance with deployments. We acknowledge support from NSF award 2018490. Plots of schematic diagrams were created using Circuitlab and DigiKey SchemeIt.

\bibliographystyle{ws-jai}
\bibliography{references/theory,references/antennas,references/calibration}

\end{document}